\documentclass{aa}  
\usepackage{graphicx,upgreek,txfonts,aas_macros,soul}
\usepackage{multirow,lscape}   
\usepackage{longtable}
\usepackage{pdflscape}
\usepackage{booktabs}
\usepackage{siunitx}
\usepackage{hyperref}
\usepackage{pdfpages}

\usepackage{color}
\begin{document}

\def\xmm {\emph{XMM--Newton}}
\def\cxo {\emph{Chandra}}
\def\swift {\emph{Swift}}
\def\frm {\emph{Fermi}}
\def\igr {\emph{INTEGRAL}}
\def\sax {\emph{BeppoSAX}}
\def\xte {\emph{RXTE}}
\def\rst {\emph{ROSAT}}
\def\asca {\emph{ASCA}}
\def\hst {\emph{HST}}
\def\nst {\emph{NuSTAR}}
\def\gaia {\emph{Gaia}}
\def\jwst {\emph{JWST}}
\def\ngc {\mbox{NGC~4427}}
\def\src {\mbox{J1229}}
\def\srclong {\mbox{XMMU~J122939.7+075333 }}
\def\flux {\mbox{erg cm$^{-2}$ s$^{-1}$}}
\def\lum {\mbox{erg s$^{-1}$}}
\def\gx {\mbox{$\Gamma_\textup{X}$}}
\def\edd {\mbox{$\lambda_\textup{Edd}$}}
\def\Hb {\mbox{$H_\beta$}}

\def\nh {$N_{\rm H}$}
\newcommand{\rev}[1]{ #1}
\newcommand{\revv}[1]{ #1}
\newcommand{\revvv}[1]{{\color{blue} #1}}
\newcommand{\revvvv}[1]{{\color{blue} #1}}


   \title{Will the real Black Hole please stand up? An Intermediate-Mass Black Hole in the Globular Cluster RZ2109}

\titlerunning{An IMBH in RZ2109}
\authorrunning{A. Sacchi et al.}

   \author{A.\,Sacchi$^\star$,\inst{1,2}
   A. Ferec$^\star$,\inst{1,3,4}
   A. Tiengo,\inst{1,3}
   R. Soria,\inst{5,6}
   P. Esposito,\inst{1,3}
   P. D'avanzo,\inst{7}
   A. De Luca,\inst{1}
   G. Lodato,\inst{8}
   M. Marelli,\inst{1}
   S. E. Motta,\inst{7,9}
   R. Salvaterra\inst{1}\\
}
   \institute{
INAF--Istituto di Astrofisica Spaziale e Fisica Cosmica di Milano, via A. Corti 12, I-20133 Milano, Italy\\
e-mail: \href{mailto:andrea.sacchi@inaf.it}{andrea.sacchi@inaf.it},\href{mailto:aymeric.ferec@iusspavia.it}{aymeric.ferec@iusspavia.it}
\and Center for Astrophysics $\vert$ Harvard \& Smithsonian, 60 Garden Street, Cambridge, MA 02138, USA
\and Scuola Universitaria Superiore IUSS, Palazzo del Broletto, piazza della Vittoria, n.15, I-27100, Pavia, Italy
\and
Department of Physics, University of Trento, Via Sommarive 14, 38123 Povo, TN, Italy
\and
INAF--Osservatorio Astrofisico di Torino, Strada Osservatorio 20, I-10025 Pino Torinese, Italy
\and
Sydney Institute for Astronomy, School of Physics A28, The University of Sydney, Sydney, NSW 2006, Australia
\and
INAF--Osservatorio Astronomico di Brera, via E. Bianchi 46, 23807 Merate (LC), Italy
\and
Department of Physics, Universit\'a degli Studi di Milano, Via Celoria 16, 20133 Milano, Italy
\and 
University of Oxford, Department of Physics, Astrophysics, Denys Wilkinson Building, Keble Road, OX13RH, Oxford, United Kingdom
}
              
  \date{Received DD Month YYYY; accepted DD Month YYYY}

  \abstract{XMMU~J122939.7+075333, an ultraluminous X-ray source in the globular cluster RZ~2109 in NGC~4472, has been a debated intermediate-mass black hole (IMBH) candidate for almost two decades. We present new \textit{XMM-Newton} and VLT/FORS2 observations showing that the system has entered a new phase. In 2024, the source was not detected in X-rays, falling below $2.6\times10^{37}$~erg~s$^{-1}$ (at 3$\sigma$), fainter than any state previously observed. In parallel, the broad [\ion{O}{III}] emission line that dominated the optical spectrum of the cluster for over a decade has continued its long-term decline, reaching the lowest equivalent width measured so far. Combined with a reanalysis of the archival X-ray flares, which yields accretor masses in the range $\sim$150--8000~M$_{\odot}$, these results are naturally explained by the evolution of a white dwarf on an eccentric orbit around an IMBH, in which mass transfer progressively drives the orbit apart. XMMU~J122939.7+075333 thus provides one of the most compelling cases to date for an IMBH in a globular cluster.}
  \maketitle
\nolinenumbers

{\renewcommand{\thefootnote}{\fnsymbol{footnote}}\footnotetext[1]{These authors contributed equally to this work.}}

\section{Introduction}
\label{sec:intro}

The nature of ultraluminous X-ray sources (ULXs) has been debated since their discovery: with X-ray luminosities exceeding $10^{39}$~erg~s$^{-1}$, they exceed the Eddington limit for a stellar-mass black hole (BH) of a few tens of solar masses, making them natural candidates for intermediate-mass black holes (IMBHs) in the mass range $10^{2}$--$10^{5}$~M$_{\odot}$, \citep[see ][for a review]{greene20}. IMBHs occupy a critical but poorly populated gap in the mass function of compact objects, bridging stellar-mass BHs and the supermassive BHs found at the centres of galaxies. Establishing their existence and characterising their demographics is key to understanding BH formation channels, the co-evolution of BHs and their host stellar systems, and the seeding of supermassive BHs at high redshift. Globular clusters (GCs) are particularly promising environments for IMBH formation, given their extreme stellar densities and the efficiency of dynamical interactions that can drive repeated stellar collisions and mergers \citep[e.g., ][]{martinez26}.

\begin{figure}[t]
	\includegraphics[width=0.9\hsize]{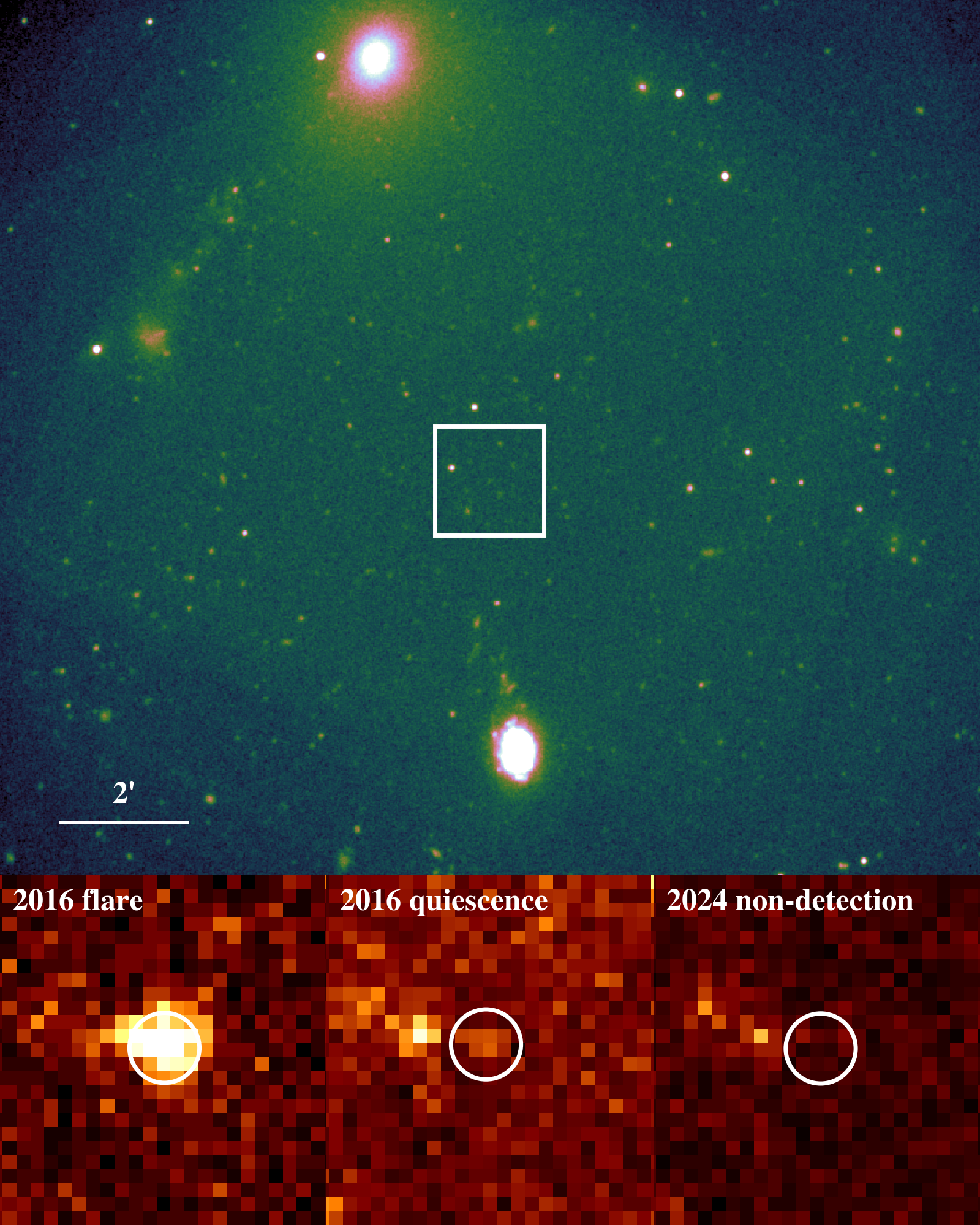}
\caption{Multiwavelength view of NGC~4472. The top panel shows the southern region of the galaxy, as seen in the UV band (resulting from a stack of 37 observations taken with \swift/UVOT, UVW2 filter), and highlighted by a white square is the region that includes RZ2109. The bottom panel shows an X-ray view of \src, from left to right, during the first 2016 flare, the 2016 quiescence, and the most recent 2024 non-detection (exposure-corrected EPIC/MOS images). 
\label{fig:rz2109}}    
\end{figure}

XMMU~J122939.7+075333 (hereafter \src) is one of the most compelling IMBH candidates in a GC to date. The source was discovered as a bright X-ray counterpart of the globular cluster RZ~2109 in the Virgo giant elliptical galaxy NGC~4472 (see Fig.~\ref{fig:rz2109}, upper panel), at a distance of $\sim$17.1~Mpc, with an X-ray luminosity of $\sim4\times10^{39}$~erg~s$^{-1}$ \citep{maccarone07}. Because this luminosity exceeds the Eddington limit for a neutron star, and because rapid variability by a factor of $\sim$7 within a single \xmm\ observation ruled out a superposition of multiple fainter sources, the source was immediately identified as a strong BH candidate. Its soft X-ray spectrum, well described by a disk-blackbody with an inner disk temperature of $\sim$0.22~keV and an implied inner disk radius of $\sim$4400~km, was interpreted as evidence for an accreting IMBH of at least a few hundred solar masses.

The IMBH interpretation, however, was soon called into question. Following the discovery of pulsations in several ULXs \citep[e.g.][]{bachetti14, israel17}, it became clear that even neutron stars can sustain accretion rates many times above their classical Eddington limit. This substantially weakened the argument that super-Eddington luminosity alone implies a massive accretor. 

In the specific case of \src, several mechanisms have been proposed to explain its X-ray and multiwavelength emission. The optical counterpart of \src\ is dominated by the presence of a broad and luminous [\ion{O}{III}]~$\lambda\lambda$4959,5007 emission line with no detectable hydrogen emission \citep{zepf07, zepf08, steele14} arising from a spatially resolved nebula \citep{peacock12b}. The hydrogen-depleted, oxygen-rich composition of the nebula points to a white dwarf (WD) donor, and the source has been widely interpreted as an ultracompact X-ray binary hosting a stellar-mass BH accreting near or above its Eddington limit \citep{zepf08, steele14, dage19}. In this picture, the accretor must be a BH, since mass transfer from a carbon-oxygen WD onto a neutron star is expected to be unstable \citep{bobrick17, church17}. Other scenarios have also been proposed, including a nova shell photoionised by the X-ray source \citep{ripamonti12}---which is, however, disfavoured by the size of the nebula \citep{peacock12b}---a hierarchical triple system \citep{maccarone10}, and the tidal disruption of a WD by an IMBH \citep{clausen11}, which is disfavoured by the decades-long persistence of the X-ray emission \citep{maccarone10}.

The nature of the source has therefore remained debated. A significant step forward came with the systematic reanalysis of all available \textit{XMM-Newton} and \cxo\ archival observations by \citet[][T22]{tiengo22}, who identified recurrent soft X-ray flares, first noticed by \citet{stiele19}, with a possible quasi-periodicity of $\sim$110~ks, which was also reported by an independent timing analysis \citep{dage24}. The soft spectrum of the flares and the striking similarity of the flaring pattern to quasi-periodic eruptions (QPEs) recently observed from galactic nuclei \citep{miniutti19,giustini20,arcodia21} led T22 to propose that \src\ may be powered by the partial tidal disruption of a WD on a highly eccentric orbit around an IMBH. In this scenario, the WD loses a small fraction of its mass at each pericentre passage, producing the observed X-ray flares, while the oxygen-rich nebula traces the unbound debris. Unlike a full disruption, such a repeated partial stripping can naturally sustain the activity of the source over decades. 

In this paper, we present new X-ray and optical observations of \src, together with a reanalysis of archival data, and interpret them in the framework of the WD--IMBH partial tidal disruption/recurrent stripping scenario. With respect to previous works, in our model we include mass transfer effects between WD and IMBH. This has a significant impact on the appearance of the system, strengthening the interpretation originally proposed by T22, which implies that \src\ harbours an IMBH. 

This paper is organized as follows: in Sec.~\ref{sec:obs} we present the observational properties of the source, considering both archival and new data. In Sec.~\ref{sec:disc} we present the previously proposed models, their shortcomings, and our model. Finally, in Sec.~\ref{sec:conclusions} we draw our conclusions and frame \src\ in the broader picture of the search for IMBHs.

\section{Observational properties}
\label{sec:obs}

\subsection{X-ray properties}
\label{sec:xray}

\subsubsection{Long-term flux evolution}
\src\ has been a luminous X-ray source for more than four decades. It was first detected by \textit{Einstein} in 1979--1981, at a 0.5--2~keV luminosity of $\sim$$9\times10^{38}$~erg~s$^{-1}$, and reached its highest recorded luminosity, $\gtrsim$$4\times10^{39}$~erg~s$^{-1}$, in the 1992 \textit{ROSAT} observations (T22). The systematic analysis of the \textit{XMM-Newton} and \textit{Chandra} archives by T22 showed that the source alternates between a bright state ($\sim$1--2$\times10^{39}$~erg~s$^{-1}$) and a faint state ($\sim$$2\times10^{38}$~erg~s$^{-1}$) through soft X-ray flares lasting a few hours. In the three consecutive 2016 \xmm\ observations, the flares are compatible with a recurrence time of $\sim$110~ks. Earlier data hint at an evolution of the flaring behaviour: the source was always found in the bright state before 2004, while the fraction of time spent in the bright state decreased to $\sim$42\% between 2004 and 2015 and to $\sim$24\% in 2016. The two long \textit{Chandra} observations of 2011 are also compatible with a shorter recurrence time of $\sim$70~ks (T22), although an alternative analysis of the entire X-ray dataset obtained a periodicity of $1.33\pm0.04$~days ($114.9\pm3.4$~ks) \citep{dage24}. Three archival \textit{Chandra}/ACIS-S observations obtained in April 2020 and March 2021 (ObsIDs 21648, 21649 and 24981, 61~ks in total), not previously reported, detect the source at a 0.3--2~keV luminosity of $\sim$$10^{38}$~erg~s$^{-1}$, consistent with the quiescent level measured in 2016 (App.~\ref{app:chandra}). \src\ was not detected in the most recent \xmm\ observation, performed in June 2024 (ObsID 0944160101) totalling $\approx130$~ks. Not only was no flare detected, but the $3\sigma$ upper limit corresponds to a luminosity of $<2.6\times10^{37}$~erg~s$^{-1}$, below the quiescent level measured in all previous observations (see Fig.~\ref{fig:rz2109}, lower panel, and App.~\ref{sec:xray_new} for details on the data reduction).

\subsubsection{Spectral properties}
We reanalysed the spectra of the 2016 \xmm\ observations (see Appendix~\ref{app:xray_spec}), the same dataset considered by T22, which offer the best data quality, separating the flaring and quiescent intervals of each observation. The quiescent emission is well described by a power law with $\Gamma = 1.9 \pm 0.1$, with no additional absorption other than the Galactic one in the direction of \src. The flares are much softer, with most of the emission below 2~keV, but retain a hard tail, which is flatter ($\Gamma = 1.3 \pm 0.2$) and about four times brighter than in quiescence. All flare spectra show an emission line at $0.64 \pm 0.01$~keV, which we identify with O\,{\sc viii}. The soft component is well described by thermal emission from a blackbody or an accretion disk. We ruled out an optically thin plasma model, which provides an acceptable fit, but the implied emitting region would be several orders of magnitude larger than allowed by the flare timescales.

\subsubsection{Black hole mass estimates}
Accretion disk models with an explicit dependence on the mass of the compact object allow us to constrain the mass of the accretor directly from the flare spectra. Across all the models we tested, spanning different assumptions on the disk structure, BH spin, inclination, and accretion rate, the best-fit masses lie in the range $\sim$150--8000~M$_{\odot}$ (a detailed description of the X-ray spectroscopic analysis of \src\ is reported in Appendix~\ref{app:xray_spec}). This range encompasses the earlier estimates based on the inner disk radius of a multicolour disk blackbody \citep[][T22]{maccarone07}, while relying on a wider and more self-consistent set of disk models, and places \src\ in the IMBH mass range. 
\subsection{Optical properties}
\label{sec:optical}

The optical spectrum of \src\ shows broad [\ion{O}{III}]~$\lambda\lambda$4959,5007 emission at the radial velocity of the cluster, with no detectable hydrogen lines \citep{zepf07, zepf08, steele14}. \textit{HST} spectroscopy resolves the emission on scales of a few pc \citep{peacock12b}, while the variability of the line suggests a considerably smaller emitting region \citep{dage19}. The equivalent width of the line remained around $\sim$30~\AA\ until 2009, declined to $\sim$13~\AA\ in 2018, and stabilised at $\sim$15--16~\AA\ between 2019 and 2022 \citep{steele11, dage19, dage24}. We obtained 14 new spectra with VLT/FORS2 over two nights in June 2024 (Appendix~\ref{app:fors2}). Measuring the equivalent width on the stacked spectrum with the same procedure as \citet{dage19}, we obtain $11 \pm 3$~\AA, the lowest value measured so far, although consistent within the uncertainties with those of 2018--2022. The [\ion{O}{III}] emission has thus decreased by a factor of $\sim$3 since 2007--2009. We interpret this long-term decline as the response of the photoionised gas to the decrease of the ionising X-ray flux (Sect.~\ref{sec:disc_mt}).

\section{Discussion}
\label{sec:disc}

\subsection{Previous interpretations and their limitations}
\label{sec:disc_models}

The nature of \src\ has been debated since its discovery, and several scenarios have been proposed. None of them, however, accounts for the full set of observed properties of the source. The superposition of multiple sources is excluded by the variability \citep{maccarone07}, and a single conventional X-ray binary is difficult to reconcile with the observed luminosity. A neutron star accretor would have to radiate at $\gtrsim$10 times its Eddington limit for decades. While in young populations, this is thought possible through strong magnetic fields \citep{israel17,mushtukov15}, such fields are not expected in the old stellar population of a GC \citep{dage19}. The most widely discussed alternative is a super-Eddington ultra-compact X-ray binary (UCXB), in which a stellar-mass BH accretes from a WD donor \citep{zepf08, steele14, dage19}. This scenario naturally explains the hydrogen-depleted, oxygen-rich nebula, and the X-ray modulation can be attributed to a warped, precessing disk or to the perturbation of a third body through the eccentric Kozai-Lidov mechanism \citep{dage24}. The latter, however, requires a tertiary on an orbit of only $\sim$20--95~min around a binary with a period of a few minutes. More importantly, the UCXB scenario does not explain the spectral behaviour of the source (i.e., the soft flares). Another---although less compelling---argument is represented by its long-term evolution: the super-Eddington phase of a UCXB is expected to last $\sim$$10^{5}$~yr \citep{bobrick17}. A tidal disruption event (TDE) of a WD by an IMBH \citep{clausen11} can account for the soft X-ray spectrum and the oxygen-rich composition of the nebula, but not for the repeated flaring activity, nor for an X-ray emission that has persisted for more than 40 years (T22).

These limitations led T22 to propose a model for \src\ inspired by the first models for QPE systems, in which a WD on a highly eccentric orbit around an IMBH is not fully disrupted but partially stripped at each pericentre passage, an interpretation also proposed for QPEs in galactic nuclei \citep{king20}. This scenario reproduces the recurrent soft flares and their timescale, and the small amount of mass accreted per flare ($\sim$few~$10^{-10}$~M$_{\odot}$; T22) allows the activity to be sustained over long timescales. In its standard formulation, however, the orbit shrinks under gravitational wave (GW) emission, so that the mass transfer rate, and hence the luminosity, should increase over time until the WD is fully disrupted \citep{zalamea10}. This is at odds with the behaviour of the source observed over the last two decades in both X-rays and optical. 

\subsection{The role of mass transfer}
\label{sec:disc_mt}

The tensions discussed above can be resolved within the scenario proposed by T22, provided that the effect of mass transfer on the orbital evolution is taken into account. In the standard treatment of repeated partial disruptions, mass transfer is assumed to have no dynamical effect on the orbit, which therefore evolves only under GW emission \citep{zalamea10}. However, \citet{yang25} showed that the angular momentum carried by the transferred mass is returned to the orbit, producing an outward acceleration that competes with GW-driven inspiral. Since in a highly eccentric orbit mass is lost only near pericentre, the pericentre distance is left unchanged, while the semi-major axis, the eccentricity, and the orbital period increase.

The relative importance of the two processes can be quantified by comparing their secular effects on the semi-major axis. Following Eq.~(35) by \citet{yang25}, mass transfer dominates over GW emission when the mass lost by the WD per orbit exceeds
\begin{equation}
\frac{|\delta M_\mathrm{WD}|}{M_\mathrm{WD}} > \sigma = 
\frac{64\pi}{5}\,\tilde{\lambda}^{-5/2}\,q\,
\frac{1 + \frac{73}{24}e^{2} + \frac{37}{96}e^{4}}{(1+e)^{9/2}}\,
\frac{\sqrt{1+q}}{(1-q)\tilde h}
,
\label{eq:mt_gw}
\end{equation}
where $q = M_\mathrm{WD}/M_\mathrm{BH}$ is the ratio between the masses of the WD and of the BH, $e$ is the orbital eccentricity, and $\tilde{\lambda} = r_\mathrm{p}c^{2}/GM_\mathrm{BH}$ is the pericentre distance in units of the gravitational radius of the BH. The pericentre distance was set by requiring the WD to fill its Roche lobe at pericentre and the eccentricity by requiring the encounter to remain grazing enough to avoid a full disruption, following T22 ($e \gtrsim 0.95$). Under the assumptions of conserved total angular momentum and mass, $\tilde h=1$ \citep[see][Sec.~3.3]{yang25}, but we also tested $\tilde h=3/4$, and the limits do not change appreciably. Because $\sigma \propto q$ and the WD radius increases with decreasing mass, lighter WDs are more prone to mass-transfer-dominated evolution.

\begin{figure}
\centering
 \includegraphics[width=\columnwidth]{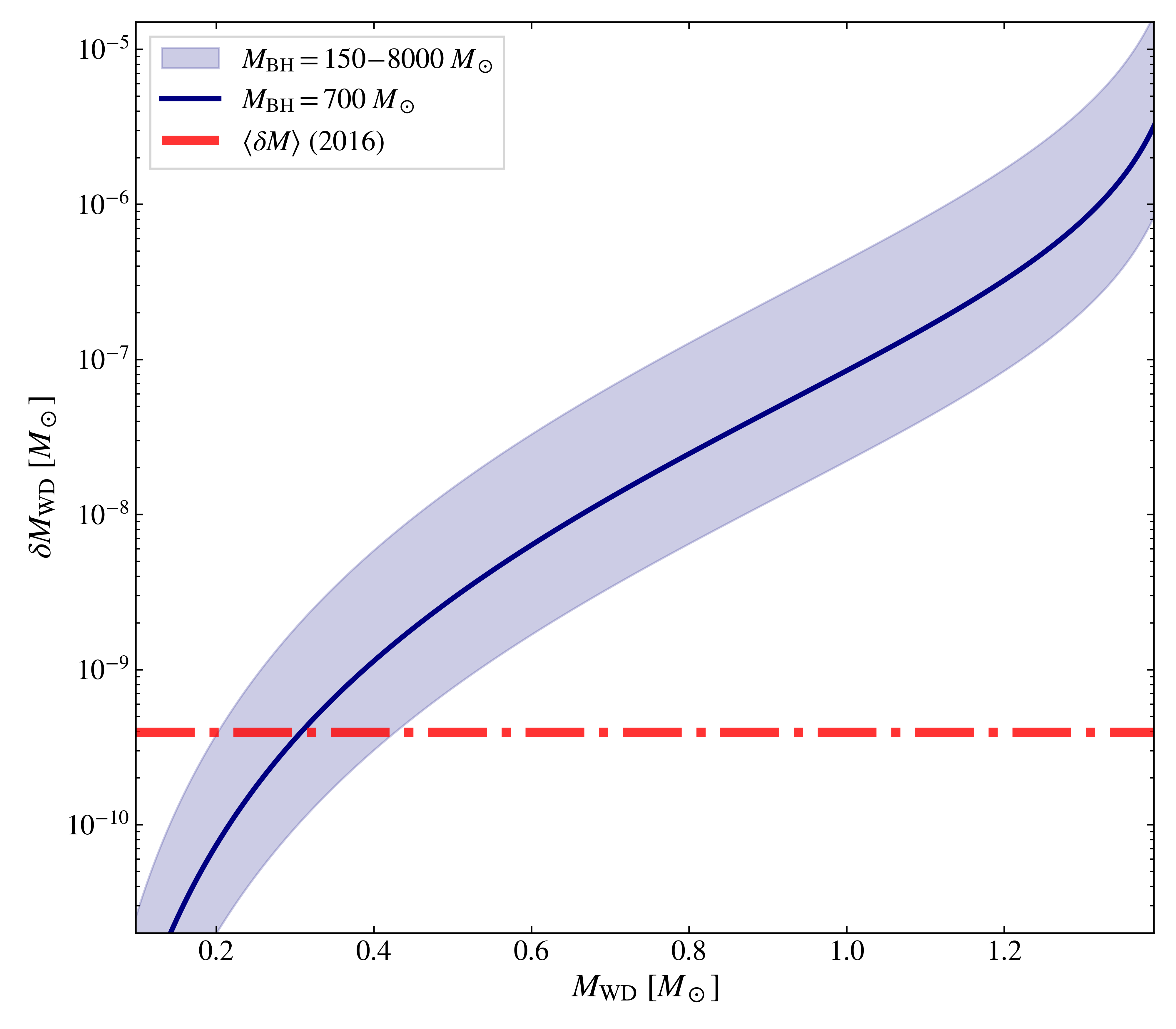}
\caption{Mass loss per orbit, as a function of the WD mass, above which mass-transfer dominates over GW emission. The solid blue line indicates the best BH-mass estimates reported by T22, while the shaded region corresponds to the range inferred by the X-ray spectroscopic analysis presented in this work. The horizontal red dash-dotted line represents the average mass loss in 2016. }
\label{fig:mt_gw}
\end{figure}

We evaluated Eq.~\ref{eq:mt_gw} for the 2016 \xmm\ observations, adopting the BH masses derived in Section~\ref{sec:xray} and the mass accreted per flare inferred from the X-ray flare energetics (T22), $\delta M = E_\mathrm{flare}/\eta c^{2}$ with $\eta = 0.1$. This estimate of $\delta M$ represents a lower limit to the mass lost by the WD per pericenter passage. It is computed from the X-ray luminosity without applying any bolometric correction, and it neglects any possible outflows, so it is likely heavily underestimated. As illustrated in Fig.~\ref{fig:mt_gw}, where the average $\delta M$ reported by T22 is shown, for a WD with a mass $\lesssim$0.4~M$_{\odot}$, and a BH with a mass in the range of $~150-8000$~M$_{\odot}$, mass transfer dominates over GW emission. 

The condition $M_\mathrm{WD} \lesssim 0.4$~M$_{\odot}$ would point to a helium-dominated WD, apparently at odds with the oxygen-rich composition of the nebula. However, the threshold in Fig.~\ref{fig:mt_gw} rises steeply with the mass lost per orbit: since our estimate of $\delta M$ is a lower limit, a mass loss larger by a factor of a few to a few tens would extend the mass-transfer-dominated regime to $M_\mathrm{WD} \sim 0.6$~M$_{\odot}$, i.e., to carbon-oxygen WDs. 

In this regime, the orbit of the WD was already expanding in 2016. We propose that the 2024 non-detection might indicate the end of this phase, and that the WD might have escaped the close orbit. As an alternative, the orbital period might have significantly increased, drastically reducing the long-term integrated luminosity powering the optical nebula and the X-ray persistent emission between flares.

\subsection{Expected rates}
\label{sec:disc_rates}

The scenario discussed above requires a WD to be bound to an IMBH on a highly eccentric orbit. A natural formation channel in dense stellar environments is the tidal capture of a WD during a close encounter with the IMBH \citep{ye23}. \citet{ye23} estimated a capture rate of $\sim$0.002~Myr$^{-1}$ for a $10^{3}$~M$_{\odot}$ IMBH at the centre of a GC of $2\times10^{5}$~M$_{\odot}$, with an upper limit of $\sim$0.01~Myr$^{-1}$ per cluster. Since the rate scales approximately as $M_\mathrm{GC}^{1/2}$ at fixed cluster size, the higher mass of RZ~2109 ($\sim$$10^{6}$~M$_{\odot}$, assuming a mass-to-light ratio $\approx2$, \citealt{maccarone07}) increases it by a factor of a few. Considering a lifetime of $\sim$~100~yr (the order of magnitude of the duration of the X-ray emission of \src), we obtain that the total number of systems \src-like in the $\sim$$7\times10^{4}$ GCs of the Virgo cluster \citep{durrell14} is $N \lesssim 10^{-1}$.

The probability of observing a system like \src\ is therefore small, although not negligible. While we assumed that all GCs host an IMBH and a maximum capture rate, several factors suggest that the inferred rates might still be conservative. Firstly, \citet{ye23} only consider tidal captures of single WDs, while exchange encounters with WDs in binaries and binary disruptions via the Hills mechanism provide additional channels \citep{hills88, ye23}. Second, IMBHs are expected to form preferentially in the most massive and dense clusters, such as RZ~2109, so that the rate is likely dominated by a small number of clusters with rates well above the average. Third, the duration of the phase in which the system is detectable may exceed the X-ray-bright phase observed so far. Finally, \src\ was identified precisely because of its exceptional properties among the $\sim$$2\times10^{4}$ extragalactic GCs searched for as X-ray sources \citep{dage24}, so that its rarity is not unexpected.

\section{Conclusions: \src\ in a broader context}
\label{sec:conclusions}

The combination of new and archival data presented in this work strongly supports the interpretation of \src\ as an IMBH of $\sim10^2-10^4$~M$_\odot$, periodically stripping a WD on a highly eccentric orbit. The recent evolution of the system, with the disappearance of the X-ray emission in 2024 and the long-term fading of the [\ion{O}{III}] line, can be understood by mass transfer driving the orbit apart, a regime that already dominated over GW emission in 2016. Although this interpretation relies on specific assumptions about the accretion flow and the orbital evolution, it offers a coherent and physically plausible framework for understanding both the recurrent soft X-ray flares and the long-term evolution of \src.

The case of \src\ also illustrates why IMBHs are so elusive. The most compelling dynamical detection to date, the IMBH of $\gtrsim$8200~M$_{\odot}$ in $\omega$~Cen, inferred from the presence of fast-moving stars in the cluster centre, is associated with no detectable X-ray or radio emission, implying an Eddington ratio $\lambda_\mathrm{Edd}=\log(L_\mathrm{bol}/L_\mathrm{Edd}) < -12$ \citep{haberle24}. In this regime, IMBHs are essentially invisible as electromagnetic sources. On the other hand, when accreting at rates comparable to those of active galactic nuclei (few $\%\lambda_\mathrm{Edd}$), an IMBH would appear as a ULX, and its emission alone would not discriminate it from super-Eddington accretion onto a stellar-mass compact object, including neutron stars \citep{bachetti14, israel17}.

Transient events, hence, provide one of the few unambiguous signatures of an IMBH, and an increasing number of sources have been interpreted in this framework, spanning a wide range of luminosities and timescales. The recurrent outbursts of HLX-1 \citep{farrell09} have recently been modelled as repeated partial disruptions of a low-mass donor by a BH of $\sim$$3\times10^{4}$~M$_{\odot}$ \citep{yu26}, or alternatively as a single super-Eddington TDE followed by radiation-pressure instabilities in the inflow during the decline \citep{soria26}; in either case, the emission is powered by a transient accretion event onto an IMBH. At the most energetic end, the \textit{Einstein Probe} transient EP250702a, a jetted, off-nuclear event peaking at $10^{47}$--$10^{49}$~erg~s$^{-1}$, has been ascribed to the full disruption of a WD by an IMBH of $<$$7.5\times10^{4}$~M$_{\odot}$ \citep{li26}. At lower luminosities, the soft transient ULX CXOU~J005440.5$-$374320 in NGC~300, with a 6-hr flux modulation and recurrent outbursts, is consistent with the recurrent stripping of a star by a $\sim$$10^{3}$~M$_{\odot}$ BH \citep{sacchi24}. Within this population, \src\ stands out as the best-characterised case in a GC. Together, these systems suggest that IMBHs in dense stellar environments may be more common than currently recognised, revealing themselves only on the rare occasions when a star wanders close enough to be disrupted.

\begin{acknowledgements}
AS acknowledges financial support from INAF Fundamental Research Grants through the ``Toward Neutron Stars Unification" Program (PI: S.Mereghetti) and ``Timing Ultraluminous X-ray sources (TULIP)" (PI: G.L.Israel). This work is partially based on observations made with ESO Telescopes at the La Silla Paranal Observatory under programme ID 113.26WZ.001.
\end{acknowledgements}

\bibliographystyle{aa} 
\bibliography{biblio} 
\appendix
\nolinenumbers
\section{X-ray observations}\label{app:xray_spec}

\subsection{New X-ray data}
\label{sec:xray_new}

\src\ was observed with \xmm\ in June 2024 (ObsID 0944160101, PI: Tiengo), for a total of 132~ks of gross exposure, but was not detected. We reduced the data following the standard procedures described in the \xmm\ cookbook\footnote{\url{https://www.cosmos.esa.int/web/xmm-newton/sas-threads}}. Since \src\ has historically shown soft X-ray flares, the standard filtering of high-background periods, based on a count-rate threshold applied to the 10--12~keV light curve of the whole field, could have removed time intervals containing a flare of the source. We therefore adopted a more cautious approach. Throughout the analysis, source counts were extracted from a circle of $15\arcsec$ radius centred on the source position, and background counts from a nearby source-free circle of $45\arcsec$ radius. We first inspected the background-subtracted light curves of the source over the entire observation, finding no evidence of flaring activity. We then extracted light curves of the whole field in two energy bands, the canonical 10--12~keV band and a 0.15--2~keV band matched to the soft emission of the source, and removed periods of high background by visual inspection, obtaining a net exposure of $\approx70$~ks in the soft, and $\approx60$~ks in the full (0.3--8~keV) band. 

Finally, we computed $3\sigma$ upper limits on the count rate of the source with the Bayesian approach of \citet{kraft91}, as implemented in the \texttt{eupper} routine\footnote{\url{https://xmm-tools.cosmos.esa.int/external/sas/current/doc/eupper/eupper.html}}. The most constraining limits were obtained with the EPIC-pn camera: $<0.6$~cts~ks$^{-1}$ in the 0.3--2~keV band and $<2.7$~cts~ks$^{-1}$ in the 0.3--8~keV band. Assuming the spectral model of the quiescent emission (Sect.~\ref{sec:xray}) and a distance of 17.1~Mpc, these correspond to luminosity upper limits of $<2.6\times10^{37}$~erg~s$^{-1}$ and $<1.1\times10^{38}$~erg~s$^{-1}$ in the same bands, respectively. These limits are deeper than those obtained in all previous \textit{Chandra} non-detections of the source (T22): converting the most constraining of them (ObsID 11274, $<0.4$~cts~ks$^{-1}$ in the 0.3--2~keV band) with the same spectral model yields $<10^{38}$~erg~s$^{-1}$ in the same band.

Since the search for flaring activity was performed on the light curves of the entire 132~ks observation, and a flare with the properties of those observed in 2016 would have been detected at $>$5$\sigma$ even during the intervals of high background, the absence of flares excludes a recurrence time shorter than $\sim$110--130~ks.

\subsection{\textit{Chandra} observations of 2020--2021}
\label{app:chandra}

RZ~2109 was observed with \textit{Chandra}/ACIS-S on 2020 April 9 (29.7~ks), 2021 March 2 (19.8~ks) and 2021 March 8 (11.5~ks) (ObsID: 21648, 21649, and 24981, PI: Zepft). The data were reprocessed with \texttt{chandra\_repro} (CIAO 4.17), and source fluxes were derived with \texttt{srcflux}, adopting the same absorbed power-law model used for the quiescent emission ($\Gamma = 1.9$, Galactic $N_\mathrm{H}$; Sect.~\ref{sec:xray}) and 3$\sigma$ (99.73\%) confidence intervals. The source region contains 2, 3 and 4 counts in the 0.3--2~keV band (5, 3 and 4 in the 0.3--8~keV band), against expected background contributions of $\lesssim$0.2 counts, corresponding to Poisson false-alarm probabilities of $10^{-3}$--$10^{-7}$ in at least one band for each observation. The resulting 0.3--2~keV luminosities are $<1.9\times10^{38}$, $0.9^{+2.8}_{-0.9}\times10^{38}$ and $2.1^{+5.0}_{-1.8}\times10^{38}$~erg~s$^{-1}$, respectively. Combining the two 2021 observations, taken six days apart, yields $L_{\rm 0.3-2\,keV} = 1.4^{+2.4}_{-1.1}\times10^{38}$~erg~s$^{-1}$. These values are consistent with the quiescent level of 2016 ($\simeq$$2.4\times10^{38}$~erg~s$^{-1}$ in the same band), and no flare-like increase in count rate is observed. Given the short exposures, however, the absence of flares does not constrain the recurrence time.

\subsection{Reanalysis of the 2016 \xmm\ dataset}

We re-analysed the three 2016 \xmm\ observations considered by T22 (ObsIDs: 0761630101, 0761630201, 0761630301, PI: Maccarone), separating the flaring and quiescent intervals of each observation according to the source light curves. We re-binned the spectra to have at least 1 count per energy bin, and we fitted the three quiescent spectra jointly in XSPEC, and did the same for the three flare spectra, adopting the modified Cash statistic \citep[W-stat;][]{cash79}. We used \texttt{tbabs} to describe photoelectric absorption, using abundances from \citet{wilms00}, with the cross-sections from \citet{verner96}, and we fixed the equivalent hydrogen column density to the Galactic value towards \src\,  ($N_\mathrm{H}=1.59\times10^{20}$~cm$^{-2}$). An additional absorber at the redshift of the source did not improve any of the fits, so we did not include it. We described the quiescent continuum with a power law using \texttt{pegpwrlw} and kept this component in the flare fits to account for their hard X-ray tail.

In addition to the photon indices reported in the main text, the joint quiescent fit gives a $2-10\rm\,keV$ flux of $(0.7\pm0.1)\times10^{-14}$\,\flux. With a bolometric correction of 10, this corresponds to \edd\,$\simeq0.03$ for a $700M_{\odot}$ black hole and \edd\, $\simeq2\times10^{-3}$ for an $8000M_{\odot}$ black hole. The same flux would instead imply an accretion rate of \edd\,$\simeq2$ for a $10M_{\odot}$ accretor. We thus have a strong dependence of the inferred Eddington ratio, which spans three orders of magnitude, on the assumed accretor mass.

\subsubsection{Modelling the soft flare component}

After accounting for the hard tail, we tested two physically distinct origins for the soft flare emission: an optically thick accretion disc and an optically thin, collisionally ionised plasma. This comparison was performed on the same flare spectra and with the same absorption prescription, so that the alternatives could be assessed directly from both their fit quality and their physical implications.

\paragraph{Accretion disc models}
    
Since neither the structure of the accretion flow nor the accretion rate is known a priori, we tested disc models ranging from non-relativistic to slim discs:
\begin{itemize}
    \item The \texttt{disk}, \texttt{diskm} and \texttt{disko} models are optically thick disc models with different assumptions about the opacity and viscous stress. The \texttt{diskm} viscosity scales with gas pressure \citep{Stella1984}, whereas \texttt{disko} describes the radiation-pressure-dominated inner disc.
    \item \texttt{grad} describes a relativistic thin disc around a Schwarzschild black hole, with the inner edge fixed at the innermost stable circular orbit \citep{Hanawa1989, Ebisawa1991}.
    \item \texttt{kerrbb} \citep{Li2005} and \texttt{kerrd} \citep{Ebisawa2003} describe geometrically thin, optically thick discs around rotating black holes and include the relativistic transfer between the disc and the observer. Their spectra depend on the black-hole mass, accretion rate, inclination, spin or inner radius, and spectral hardening factor.
    \item \texttt{slimbh} includes radial advection and the change in disc structure expected as the luminosity approaches the Eddington limit \citep{Sadowski2011}.
\end{itemize}

\begin{figure}[t]
    \centering
    \includegraphics[width=\columnwidth]{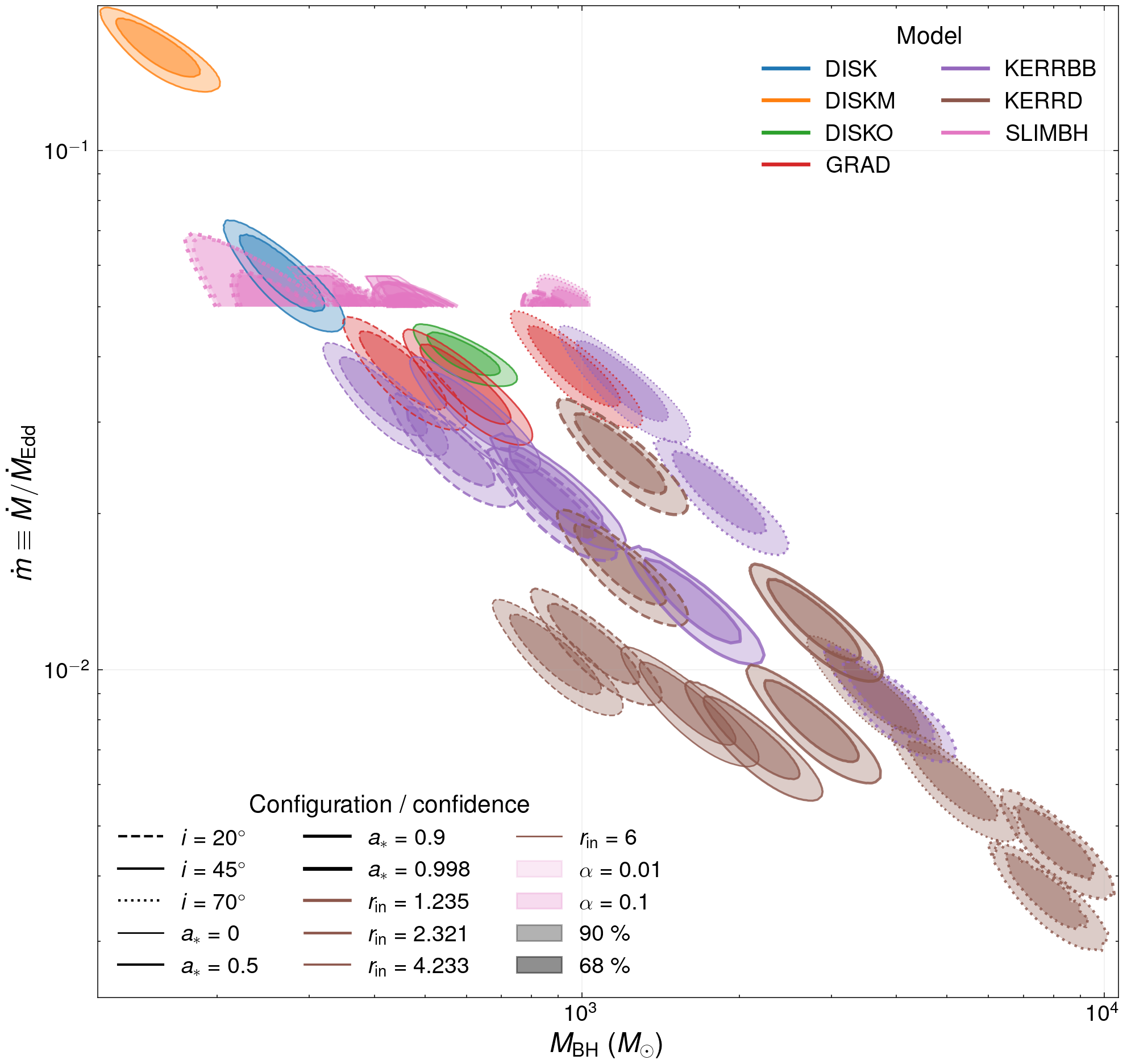}
    \caption{Confidence regions in the black-hole mass and dimensionless
    accretion-rate plane for the retained accretion-disc models. Colours identify
    the model families, while line styles distinguish the fixed inclination,
    spin, inner-radius, or viscosity configurations. The inner and outer regions
    correspond to confidence levels of 68 and 90 per cent, respectively.}
    \label{fig:disc-confidence-regions}
\end{figure}

We fitted each disc model together with the hard power law and the narrow Gaussian line described below, with the source distance fixed to that of NGC~4472. Since the \xmm\ spectra alone cannot constrain the
inclination, spin, viscosity or colour-correction factor, we repeated the fits over representative fixed values. Where applicable, we considered inclinations of $i=20^\circ$, $45^\circ$ and $70^\circ$, and dimensionless spins of $a_*=0$, $0.5$ and $0.9$, with additional $a_*=0.998$ configurations for \texttt{slimbh}. 
To compare the models, we converted all accretion rates to Eddington units using $\dot{M}_{\rm Edd}=L_{\rm Edd}/(\eta c^2)$ with $\eta=0.1$. The corresponding 68 and 90 per cent confidence regions in the $M_{\rm BH}$--$\dot{M}/\dot{M}_{\rm Edd}$ plane are shown in Fig.~\ref{fig:disc-confidence-regions} and the best-fitting parameters of the different disc models are summarised in Tab.~\ref{tab:retained-disc-configurations}.

\paragraph{The emission feature near 0.65 keV}

\begin{figure}[t]
\centering
\includegraphics[width=\columnwidth]{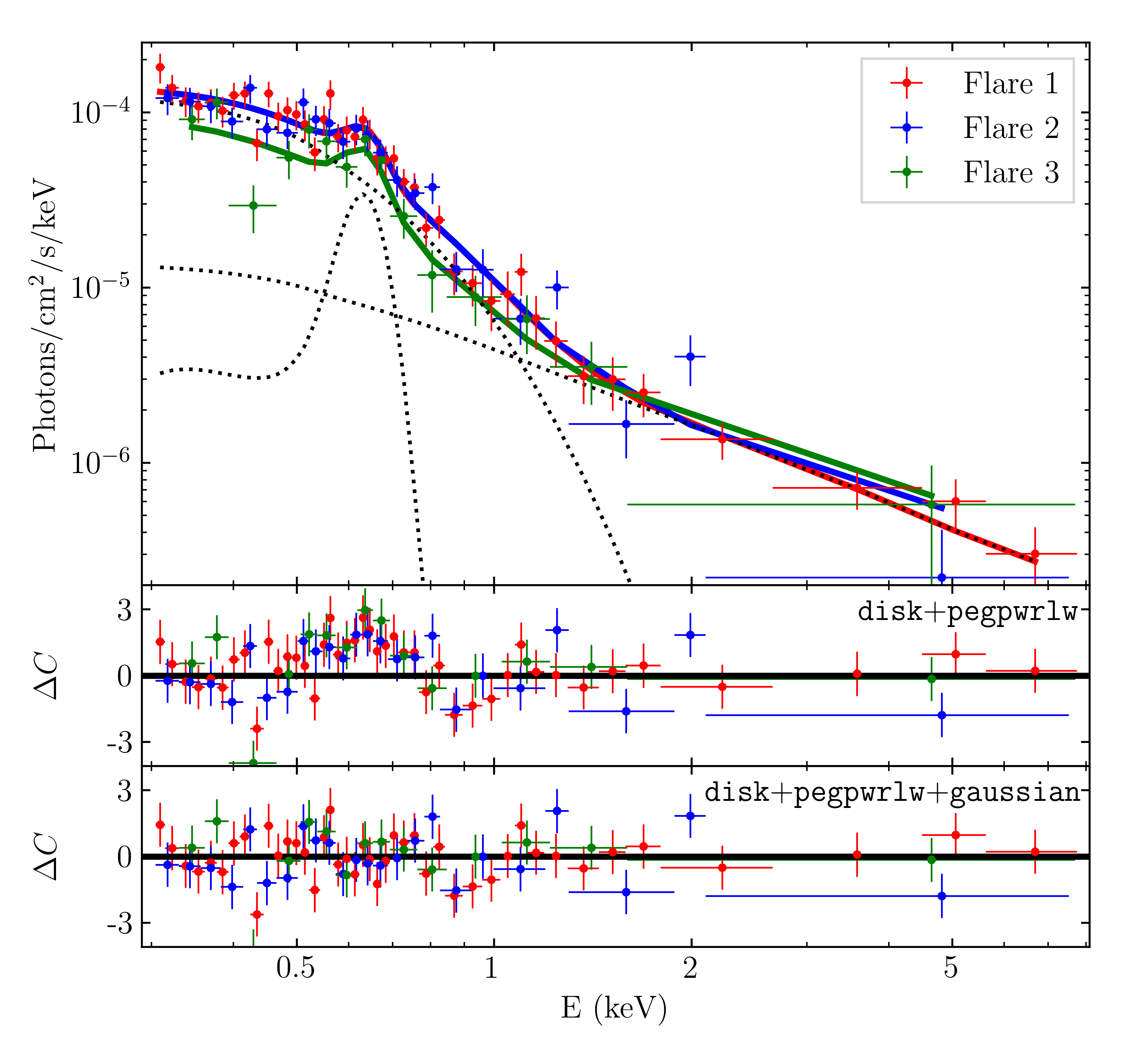}
\caption{Background-subtracted spectra of the three 2016 flares, shown with the best-fitting disc, power-law, and Gaussian components. The middle and bottom panels show the fit residuals, expressed as contributions to the $C$-statistic, before and after adding the Gaussian emission line, respectively.}
\label{fig:flare-spectral-fits}
\end{figure}

The disc+power-law fits leave positive residuals around 0.65\,keV in the flare spectra (Fig.~\ref{fig:flare-spectral-fits}, middle panel). We modelled them with an unresolved Gaussian line (intrinsic width fixed to zero), with free centroid and normalisation. Adding the line improves the fit statistic by $\Delta C\simeq45$ for two additional free parameters and largely removes the residuals
(Fig.~\ref{fig:flare-spectral-fits}, bottom panel). The best-fitting centroid of the line is $0.64\pm0.01 \rm\, keV$, consistent within the uncertainties with the \ion{O}{VIII} Ly$\alpha$ transition, expected at 0.65~keV for the radial velocity of RZ 2109.

\paragraph{Optically thin plasma models}

To test whether the soft emission requires an accretion disc at all, we also replaced the disc component with the collisionally ionised plasma models \texttt{apec} \citep{Smith2001} and \texttt{mekal} \citep{Mewe1985,Liedahl1995}, keeping the power law for the hard tail. Models with solar abundances provide unacceptable fits. Leaving the metallicity free improves the fits but drives it to best-fitting values of $Z\simeq0.04-0.05\,Z_{\odot}$, with the broader confidence regions spanning approximately $0.03-0.07\,Z_{\odot}$ at $kT\simeq0.19-0.23\rm\,keV$. The plasma normalisations imply an emission measure of
\begin{equation}
    {\cal E}=\int n_{\rm e}n_{\rm H}\,{\rm d}V \simeq6.3\times10^{60}\ {\rm cm}^{-3}.
\end{equation}
For $n_{\rm e}=n_{\rm H}=0.07$~cm$^{-3}$, as measured for the ionised intra-cluster gas in 47\,Tuc \citep{Freire2001}, a uniform sphere would need a radius of $\simeq210$\,pc, much larger than a globular cluster and incompatible with the hour-scale evolution of the soft component. If, instead, we assume the size of the emitting region from the light-crossing limit inferred from a representative flare width $R\lesssim3\times10^{14}$~cm, this would require a density of $n_{\rm e}\simeq n_{\rm H}\simeq2.4\times10^{8}$~cm$^{-3}$. This value is greater than that of the densest molecular clouds \citep{Syed2020} and would not be plausible for diffuse intra-cluster gas. We therefore rule out diffuse thermal gas in the cluster as the origin of the soft flare emission.

\begin{figure}[t]
\centering
\includegraphics[width=\columnwidth]{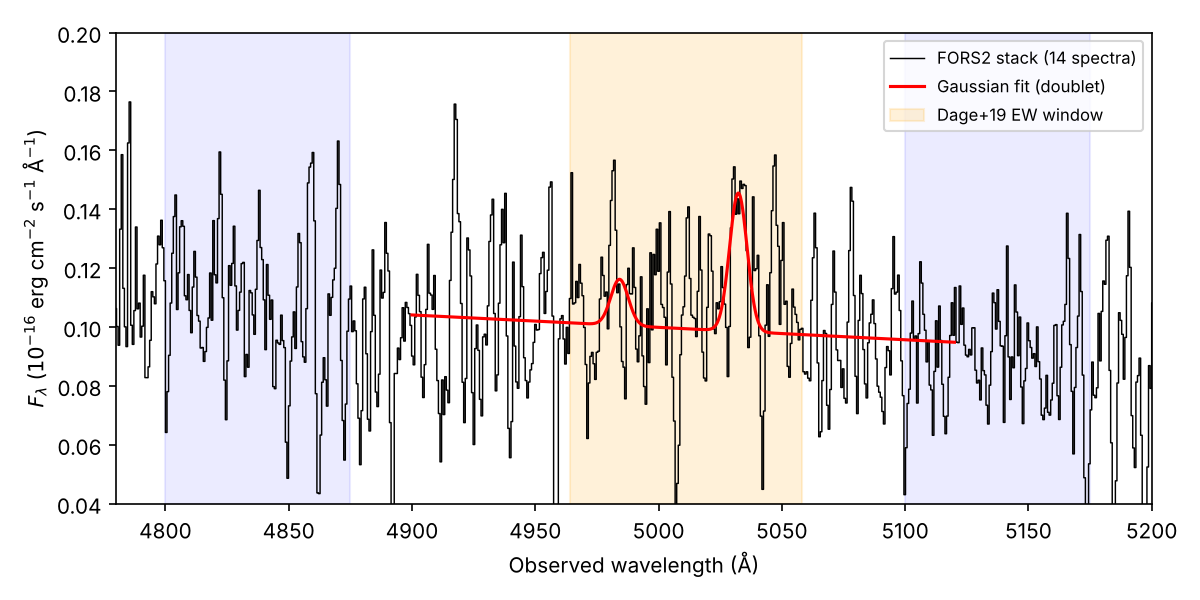}
\caption{Weighted stack of the 14 VLT/FORS2 spectra of RZ~2109 around the [\ion{O}{III}]~$\lambda\lambda$4959,5007 doublet, after removal of cosmic rays. The orange shaded region marks the window over which the equivalent width is integrated, and the blue shaded regions are the bands used to estimate the continuum, following \citet{dage19}. The red line shows the best-fitting model, consisting of a linear continuum and two Gaussians with equal width, linked centroids, and a fixed 3:1 flux ratio.}
\label{fig:fors2_stack}
\end{figure}

\section{VLT/FORS2 observations and data analysis}
\label{app:fors2}

RZ~2109 was observed (Joint \xmm/VLT proposal, PI: Tiengo) with the FORS2 spectrograph at the VLT over two nights in June 2024, for a total of 14 spectra (7 per night), using a $1\arcsec$ slit. Over the sequence, the ambient seeing ranged between $0\farcs62$ and $0\farcs87$, while the airmass increased from $\sim$1.2 to $\sim$1.4. The data were reduced with the standard ESO FORS2 pipeline using default parameters, which provides 2D spectra calibrated in wavelength and flux. We extracted the 1D spectra from the reduced 2D frames, obtaining spectra calibrated in wavelength (\AA) and flux density ($10^{-16}$~erg~cm$^{-2}$~s$^{-1}$~\AA$^{-1}$). The continuum level decreases by approximately a factor of two along the sequence, which we ascribe mainly to the increasing airmass, although a contribution from non-photometric conditions cannot be excluded. This does not affect the equivalent width measurements, which are normalised to the local continuum.

Several spectra are affected by cosmic rays, some of which fall within the [\ion{O}{III}] region. To remove them, we normalised each spectrum to its median continuum level, built a median template from the 14 normalised spectra, and replaced all pixels deviating by more than $5\sigma$ from the template (and their adjacent pixels) with the corresponding template values. Since the [\ion{O}{III}] emission is present in all spectra, this procedure removes transient artefacts without affecting the line. We then combined the cleaned spectra with inverse-variance weights, estimated from the dispersion of the continuum, both for each night separately and for the whole dataset.

To allow a direct comparison with previous observations, we measured the equivalent width of the [\ion{O}{III}] emission following exactly the procedure of \citet{dage19}: the continuum was estimated from two line-free bands (4800--4875~\AA\ and 5100--5175~\AA), averaging randomly selected 25~\AA-wide sub-regions and interpolating linearly between them, and the excess flux was integrated over 4964--5058~\AA. The procedure was repeated 100 times to estimate the uncertainty associated with the continuum placement, which we combined with the statistical noise of the spectra. We obtained equivalent widths of $12 \pm 3$~\AA\ and $8 \pm 3$~\AA\ for the stacks of the first and second night, respectively, and $11 \pm 3$~\AA\ for the full stack (Fig.~\ref{fig:fors2_stack}). Applying the same procedure to line-free windows of the same width yields values scattered by $\pm$5--10~\AA, owing to the absorption features of the cluster and to the shape of 
the continuum. This systematic uncertainty, however, largely cancels in the comparison with \citet{dage19, dage24}, since the measurements refer to the same object and adopt the same spectral windows.

Both components of the doublet are detected in the full stack. Fitting them with two Gaussians of equal width, a fixed flux ratio of 3:1, and linked centroids, on top of a linear continuum, we obtain a centroid of $5032.4 \pm 0.8$~\AA\ for the $\lambda$5007 line, corresponding to a velocity of $1530 \pm 50$~km~s$^{-1}$, consistent with the radial velocity of RZ~2109 ($1475 \pm 7$~km~s$^{-1}$; \citealt{zepf07}), a FWHM of $500 \pm 110$~km~s$^{-1}$, and a flux of $(4.2 \pm 1.2) \times 10^{-17}$~erg~cm$^{-2}$~s$^{-1}$, corresponding to an equivalent width of $\sim$6~\AA\ for the doublet. The difference with respect to the value obtained over the broader window of \citet{dage19} suggests the presence of additional flux in broad wings, as observed in previous epochs \citep{zepf08, dage19}, although the signal-to-noise ratio of our data does not allow us to constrain them reliably.

\clearpage
\onecolumn

\begingroup
\footnotesize
\setlength{\LTleft}{0pt}
\setlength{\LTright}{0pt}
\setlength{\defaultaddspace}{3pt}
\setlength{\LTpost}{4pt}
\sisetup{table-align-text-post=false}

\begingroup
\footnotesize
\setlength{\tabcolsep}{4pt}
\setlength{\LTleft}{0pt}
\setlength{\LTright}{0pt}
\renewcommand{\arraystretch}{1.12}
\begin{longtable}{@{\extracolsep{\fill}}lccccccc@{}}
\caption{Best-fitting parameters of all retained accretion disc configurations.}
\label{tab:retained-disc-configurations}\\
\hline\hline
 & & \multicolumn{2}{c}{Fitted / derived quantities}
& \multicolumn{4}{c}{Fixed / model-implied quantities} \\
\cline{3-4}\cline{5-8}
Model & $C$ & $M_{\rm BH}$ & $L/L_{\rm Edd}$
& $i$ & $a_*$ & $\alpha$ & $R_{\rm in}$ \\
 & (110 d.o.f.) & [M$_{\odot}$] & [\%] & [deg] & & & [$GM/c^2$] \\
\hline
\endfirsthead
\caption{continued.}\\
\hline\hline
 & & \multicolumn{2}{c}{Fitted / derived quantities}
& \multicolumn{4}{c}{Fixed / model-implied quantities} \\
\cline{3-4}\cline{5-8}
Model & $C$ & $M_{\rm BH}$ & $L/L_{\rm Edd}$
& $i$ & $a_*$ & $\alpha$ & $R_{\rm in}$ or $R_{\rm ISCO}$ \\
 & (110 d.o.f.) & [M$_{\odot}$] & [\%] & [deg] & & & [$GM/c^2$] \\
\hline
\endhead
\hline
\multicolumn{8}{r}{Continued on next page}\\
\endfoot
\hline
\endlastfoot
\texttt{disk} & 124.32 & $264_{-55}^{+85}$ & $5.85_{-1.32}^{+1.44}$ & -- & -- & -- & -- \\
\texttt{diskm} & 126.63 & $153_{-31}^{+49}$ & $15.8_{-2.7}^{+2.9}$ & -- & -- & -- & -- \\
\texttt{disko} & 127.15 & $586_{-104}^{+162}$ & $4.09_{-0.56}^{+0.51}$ & -- & -- & -- & -- \\
\hline
\texttt{grad} & 124.41 & $451_{-96}^{+149}$ & $3.79_{-0.89}^{+0.96}$ & $\mathbf{20}$ & $\mathbf{0}$ & -- & $\mathbf{6}$ \\
\texttt{grad} & 124.61 & $595_{-132}^{+205}$ & $3.57_{-0.85}^{+0.93}$ & $\mathbf{45}$ & $\mathbf{0}$ & -- & $\mathbf{6}$ \\
\texttt{grad} & 124.74 & $961_{-217}^{+338}$ & $3.86_{-0.93}^{+1.01}$ & $\mathbf{70}$ & $\mathbf{0}$ & -- & $\mathbf{6}$ \\
\hline
\texttt{kerrbb} & 124.44 & $414_{-89}^{+138}$ & $3.38_{-0.80}^{+0.87}$ & $\mathbf{20}$ & $\mathbf{0}$ & -- & $\mathbf{6}$ \\
\texttt{kerrbb} & 124.67 & $614_{-137}^{+214}$ & $3.16_{-0.75}^{+0.81}$ & $\mathbf{45}$ & $\mathbf{0}$ & -- & $\mathbf{6}$ \\
\texttt{kerrbb} & 124.74 & $1188_{-268}^{+417}$ & $3.62_{-0.87}^{+0.94}$ & $\mathbf{70}$ & $\mathbf{0}$ & -- & $\mathbf{6}$ \\
\texttt{kerrbb} & 124.59 & $554_{-111}^{+177}$ & $2.67_{-0.59}^{+0.67}$ & $\mathbf{20}$ & $\mathbf{0.5}$ & -- & $\mathbf{4.233}$ \\
\texttt{kerrbb} & 124.92 & $879_{-211}^{+316}$ & $2.23_{-0.51}^{+0.56}$ & $\mathbf{45}$ & $\mathbf{0.5}$ & -- & $\mathbf{4.233}$ \\
\texttt{kerrbb} & 124.91 & $1808_{-434}^{+651}$ & $2.18_{-0.50}^{+0.55}$ & $\mathbf{70}$ & $\mathbf{0.5}$ & -- & $\mathbf{4.233}$ \\
\texttt{kerrbb} & 124.68 & $860_{-172}^{+275}$ & $2.11_{-0.46}^{+0.53}$ & $\mathbf{20}$ & $\mathbf{0.9}$ & -- & $\mathbf{2.321}$ \\
\texttt{kerrbb} & 125.07 & $1606_{-385}^{+578}$ & $1.35_{-0.31}^{+0.34}$ & $\mathbf{45}$ & $\mathbf{0.9}$ & -- & $\mathbf{2.321}$ \\
\texttt{kerrbb} & 124.74 & $3819_{-764}^{+1375}$ & $0.87_{-0.19}^{+0.22}$ & $\mathbf{70}$ & $\mathbf{0.9}$ & -- & $\mathbf{2.321}$ \\
\hline
\texttt{kerrd} & 124.63 & $1177_{-262}^{+408}$ & $2.62_{-0.63}^{+0.69}$ & $\mathbf{20}$ & $\mathbf{0.998}$ & -- & $\mathbf{1.235}$ \\
\texttt{kerrd} & 124.73 & $2768_{-627}^{+976}$ & $1.26_{-0.30}^{+0.33}$ & $\mathbf{45}$ & $\mathbf{0.998}$ & -- & $\mathbf{1.235}$ \\
\texttt{kerrd} & 124.18 & $7991_{-1602}^{+2492}$ & $0.474_{-0.112}^{+0.112}$ & $\mathbf{70}$ & $\mathbf{0.998}$ & -- & $\mathbf{1.235}$ \\
\texttt{kerrd} & 124.65 & $1177_{-264}^{+410}$ & $1.60_{-0.38}^{+0.41}$ & $\mathbf{20}$ & $\mathbf{0.998}$ & -- & $\mathbf{2.321}$ \\
\texttt{kerrd} & 124.81 & $2738_{-631}^{+981}$ & $0.801_{-0.196}^{+0.214}$ & $\mathbf{45}$ & $\mathbf{0.998}$ & -- & $\mathbf{2.321}$ \\
\texttt{kerrd} & 124.35 & $7717_{-1613}^{+2509}$ & $0.375_{-0.087}^{+0.093}$ & $\mathbf{70}$ & $\mathbf{0.998}$ & -- & $\mathbf{2.321}$ \\
\texttt{kerrd} & 124.67 & $1048_{-235}^{+366}$ & $1.13_{-0.27}^{+0.29}$ & $\mathbf{20}$ & $\mathbf{0.998}$ & -- & $\mathbf{4.233}$ \\
\texttt{kerrd} & 124.94 & $2105_{-495}^{+770}$ & $0.744_{-0.184}^{+0.205}$ & $\mathbf{45}$ & $\mathbf{0.998}$ & -- & $\mathbf{4.233}$ \\
\texttt{kerrd} & 124.64 & $5100_{-1139}^{+1771}$ & $0.615_{-0.147}^{+0.157}$ & $\mathbf{70}$ & $\mathbf{0.998}$ & -- & $\mathbf{4.233}$ \\
\texttt{kerrd} & 124.64 & $885_{-198}^{+307}$ & $1.08_{-0.26}^{+0.28}$ & $\mathbf{20}$ & $\mathbf{0.998}$ & -- & $\mathbf{6}$ \\
\texttt{kerrd} & 124.95 & $1588_{-375}^{+583}$ & $0.866_{-0.215}^{+0.240}$ & $\mathbf{45}$ & $\mathbf{0.998}$ & -- & $\mathbf{6}$ \\
\texttt{kerrd} & 124.84 & $3576_{-828}^{+1288}$ & $0.912_{-0.224}^{+0.246}$ & $\mathbf{70}$ & $\mathbf{0.998}$ & -- & $\mathbf{6}$ \\
\hline
\texttt{slimbh} & 183.77 & $318_{-41}^{+71}$ & $5.72_{-0.72}^{+0.24}$ & $\mathbf{20}$ & $\mathbf{0}$ & $\mathbf{0.01}$ & $\mathbf{6}$ \\
\texttt{slimbh} & 149.49 & $479_{-92}^{+46}$ & $5.00_{\mathrm{n.c.}}^{+0.72}$ & $\mathbf{45}$ & $\mathbf{0}$ & $\mathbf{0.01}$ & $\mathbf{6}$ \\
\texttt{slimbh} & 130.68 & $981_{-158}^{+45}$ & $5.00_{\mathrm{n.c.}}^{+0.72}$ & $\mathbf{70}$ & $\mathbf{0}$ & $\mathbf{0.01}$ & $\mathbf{6}$ \\
\texttt{slimbh} & 189.17 & $328_{-42}^{+63}$ & $5.48_{-0.48}^{+0.24}$ & $\mathbf{20}$ & $\mathbf{0}$ & $\mathbf{0.10}$ & $\mathbf{6}$ \\
\texttt{slimbh} & 152.30 & $472_{-75}^{+45}$ & $5.00_{\mathrm{n.c.}}^{+0.72}$ & $\mathbf{45}$ & $\mathbf{0}$ & $\mathbf{0.10}$ & $\mathbf{6}$ \\
\texttt{slimbh} & 131.44 & $969_{-137}^{+69}$ & $5.00_{\mathrm{n.c.}}^{+0.60}$ & $\mathbf{70}$ & $\mathbf{0}$ & $\mathbf{0.10}$ & $\mathbf{6}$ \\
\texttt{slimbh} & 189.28 & $380_{-44}^{+33}$ & $5.00_{\mathrm{n.c.}}^{+0.48}$ & $\mathbf{20}$ & $\mathbf{0.5}$ & $\mathbf{0.01}$ & $\mathbf{4.233}$ \\
\texttt{slimbh} & 175.14 & $468_{-41}^{+27}$ & $5.00_{\mathrm{n.c.}}^{+0.24}$ & $\mathbf{45}$ & $\mathbf{0.5}$ & $\mathbf{0.01}$ & $\mathbf{4.233}$ \\
\texttt{slimbh} & 165.30 & $869_{-81}^{+81}$ & $5.00_{\mathrm{n.c.}}^{+0.12}$ & $\mathbf{70}$ & $\mathbf{0.5}$ & $\mathbf{0.01}$ & $\mathbf{4.233}$ \\
\texttt{slimbh} & 195.64 & $371_{-33}^{+33}$ & $5.00_{\mathrm{n.c.}}^{+0.24}$ & $\mathbf{20}$ & $\mathbf{0.5}$ & $\mathbf{0.10}$ & $\mathbf{4.233}$ \\
\texttt{slimbh} & 181.53 & $456_{-27}^{+27}$ & $5.00_{\mathrm{n.c.}}^{+0.24}$ & $\mathbf{45}$ & $\mathbf{0.5}$ & $\mathbf{0.10}$ & $\mathbf{4.233}$ \\
\texttt{slimbh} & 169.90 & $844_{-54}^{+81}$ & $5.00_{\mathrm{n.c.}}^{+0.12}$ & $\mathbf{70}$ & $\mathbf{0.5}$ & $\mathbf{0.10}$ & $\mathbf{4.233}$ \\
\texttt{slimbh} & 180.87 & $464_{-28}^{+42}$ & $5.00_{\mathrm{n.c.}}^{+0.12}$ & $\mathbf{20}$ & $\mathbf{0.9}$ & $\mathbf{0.01}$ & $\mathbf{2.321}$ \\
\texttt{slimbh} & 252.71 & $457_{-16}^{+31}$ & $5.00_{\mathrm{n.c.}}^{+0.12}$ & $\mathbf{45}$ & $\mathbf{0.9}$ & $\mathbf{0.01}$ & $\mathbf{2.321}$ \\
\texttt{slimbh} & 243.16 & $384_{-49}^{+66}$ & $5.00_{\mathrm{n.c.}}^{+0.48}$ & $\mathbf{70}$ & $\mathbf{0.9}$ & $\mathbf{0.01}$ & $\mathbf{2.321}$ \\
\texttt{slimbh} & 187.52 & $452_{-28}^{+42}$ & $5.00_{\mathrm{n.c.}}^{+0.12}$ & $\mathbf{20}$ & $\mathbf{0.9}$ & $\mathbf{0.10}$ & $\mathbf{2.321}$ \\
\texttt{slimbh} & 262.27 & $457_{-31}^{+31}$ & $5.00_{\mathrm{n.c.}}^{\mathrm{u.r.}}$ & $\mathbf{45}$ & $\mathbf{0.9}$ & $\mathbf{0.10}$ & $\mathbf{2.321}$ \\
\texttt{slimbh} & 245.62 & $381_{-49}^{+65}$ & $5.00_{\mathrm{n.c.}}^{+0.48}$ & $\mathbf{70}$ & $\mathbf{0.9}$ & $\mathbf{0.10}$ & $\mathbf{2.321}$ \\
\texttt{slimbh} & 140.31 & $863_{-73}^{+73}$ & $5.00_{\mathrm{n.c.}}^{+0.24}$ & $\mathbf{20}$ & $\mathbf{0.998}$ & $\mathbf{0.01}$ & $\mathbf{1.237}$ \\
\texttt{slimbh} & 220.83 & $496_{-88}^{+70}$ & $5.00_{\mathrm{n.c.}}^{+0.48}$ & $\mathbf{45}$ & $\mathbf{0.998}$ & $\mathbf{0.01}$ & $\mathbf{1.237}$ \\
\texttt{slimbh} & 262.37 & $265_{-85}^{+59}$ & $5.00_{\mathrm{n.c.}}^{+1.68}$ & $\mathbf{70}$ & $\mathbf{0.998}$ & $\mathbf{0.01}$ & $\mathbf{1.237}$ \\
\texttt{slimbh} & 142.99 & $853_{-75}^{+75}$ & $5.00_{\mathrm{n.c.}}^{+0.24}$ & $\mathbf{20}$ & $\mathbf{0.998}$ & $\mathbf{0.10}$ & $\mathbf{1.237}$ \\
\texttt{slimbh} & 222.51 & $495_{-87}^{+70}$ & $5.00_{\mathrm{n.c.}}^{+0.48}$ & $\mathbf{45}$ & $\mathbf{0.998}$ & $\mathbf{0.10}$ & $\mathbf{1.237}$ \\
\texttt{slimbh} & 261.95 & $265_{-85}^{+59}$ & $5.00_{\mathrm{n.c.}}^{+1.92}$ & $\mathbf{70}$ & $\mathbf{0.998}$ & $\mathbf{0.10}$ & $\mathbf{1.237}$ \\
\end{longtable}
\tablefoot{
Best-fit parameters of the accretion disc models investigated. All fits use the same 117 spectral bins and have 110 degrees of freedom. The values shown in bold are fixed inputs or reference quantities determined by
the adopted model configuration, and a dash indicates a parameter that does not exist in the model. The uncertainties are the projections of the joint 90\% confidence region. For the latter, the notation \textit{n.c.} represents an endpoint that remains unconstrained beyond a grid boundary while \textit{u.r.} represents an upper displacement unresolved by the sampled grid.
}
\par
\endgroup

\clearpage
\twocolumn

\end{document}